\documentclass[review]{elsarticle}
\graphicspath{{figures/}}
\usepackage[T1]{fontenc}
\usepackage[utf8]{inputenc}
\usepackage{lmodern}
\usepackage{graphicx}
\usepackage{amsmath,amssymb,amsfonts}
\usepackage{booktabs}
\usepackage{multirow}
\usepackage{array}
\usepackage{tabularx}
\usepackage{xcolor}
\usepackage{placeins}
\usepackage{float}
\usepackage{verbatim}
\usepackage{apalike}
\usepackage[hidelinks]{hyperref}
\restylefloat{figure}
\floatstyle{plaintop}
\restylefloat{table}

\makeatletter
\def\ps@pprintTitle{%
  \let\@oddhead\@empty
  \let\@evenhead\@empty
  \def\@oddfoot{\footnotesize\itshape Preprint\hfill\today}%
  \let\@evenfoot\@oddfoot}
\makeatother
\biboptions{authoryear}

\begin{document}
\begin{frontmatter}

\begin{titlepage}
\begin{center}
\vspace*{1cm}
\textbf{\large RAAP: A Resource-Aware Adaptive Prediction System for Event-Structured
Dynamic Interactions --- Evidence from Battle-Royale Fight Prediction}
\vspace{1.5cm}

Minxing Wang$^{a}$ (wangminxing581@gmail.com), Pavel Braslavski$^{b,a}$, \\
Dmitry I. Ignatov$^{a}$ \\
\hspace{10pt}
\begin{flushleft}
\small
$^a$ Department of Computer Science, HSE University, Moscow, 11 Pokrovskiy Boulevard, 109028, Russia \\
$^b$ Institute of Natural Sciences and Mathematics, Ural Federal University, Yekaterinburg, 19 Mira, 620062, Russia

\vspace{1cm}
\textbf{Corresponding author at: Department of Computer Science, HSE University, Moscow, 11 Pokrovskiy Boulevard, 109028, Russia.} \\
Minxing Wang \\
Department of Computer Science, HSE University \\
Moscow, 11 Pokrovskiy Boulevard, 109028, Russia \\
Email: wangminxing581@gmail.com
\end{flushleft}
\end{center}
\end{titlepage}

\title{RAAP: A Resource-Aware Adaptive Prediction System for Event-Structured
Dynamic Interactions --- Evidence from Battle-Royale Fight Prediction}

\author[label1]{Minxing Wang \corref{cor1}}
\ead{wangminxing581@gmail.com}

\author[label2,label1]{Pavel Braslavski}

\author[label1]{Dmitry I. Ignatov}

\cortext[cor1]{Corresponding author.}
\address[label1]{Department of Computer Science, HSE University, Moscow, 11 Pokrovskiy Boulevard, 109028, Russia}
\address[label2]{Institute of Natural Sciences and Mathematics, Ural Federal University, Yekaterinburg, 19 Mira, 620062, Russia}

\begin{abstract}
Event-structured dynamic interactions---focal interactions repeatedly perturbed
by external events---pose a system problem: represent the perturbation, deploy
cheaply, and decide when another observation is worth its wait. We present RAAP,
evaluated on Apex Legends Global Series battle-royale fight prediction: an open
setting with directional third-party intervention and informative censoring.
Stage~I introduces R2e, an event-aware log-odds correction on the focal bilateral
predictor that adds about $+0.014$ AUC on HGB, where static third-party features
are not established. Stage~II distils an R2e-corrected TabICLv2 teacher into
32-dimensional TabM students; at $k=4$ it matches the teacher (AUC 0.9200 vs
0.9198; Brier 0.1138 vs 0.1143), non-inferior within margins of AUC 0.005 and
Brier 0.003. Stage~III uses a confidence-gated policy with a
continuation guardrail under a Brier-equivalent waiting penalty. At
$\lambda=0.0025$, $J=0.0160$ and $0.0196$ on Storm Point and
E-District ($+0.0047/+0.0047$ over fixed $k=12$); at $\lambda=0.005$, $0.0084$
and $0.0099$ ($+0.0144/+0.0119$). Over the $\lambda$ grid (0.0005--0.01), paired
95\% intervals exclude zero against $k=12$ at 17/20 (Storm Point) and 19/20
(E-District), and against $k=8$ at 20/20 on both maps. A confidence-only ablation
is within 0.0008/0.0002 in $J$, identifying the confidence margin as
first-order; the continuation term is a guardrail and router. A sealed 366-game
holdout confirms the R2e gain, capability transfer, and Stage III frontier.
\end{abstract}


\end{frontmatter}

% =====================================================================
\section{Introduction}
\label{sec:intro}

Many prediction problems are event-structured dynamic interactions: a focal
interaction between two parties unfolds over time while external events perturb
it. The system question is not only which model to use. It is also how to
represent the perturbation, how to deploy the predictor at low computational
cost, and when another observation is worth its wait.

Battle-royale fights are a demanding instance of this class. A fight is a dyadic
encounter between two focal teams: two lineups meet, exchange damage, and one
side is eliminated or disengages. The episode is short, event-rich, and
observation is irreversible once the fight ends. Dota~2 team fights are a useful
reference: they are bounded episodes in which two lineups commit resources, and
the outcome is read as a test of composition, execution, and timing
\citep{drachen2014skill}. A battle-royale fight differs in one structural
respect: it is rarely closed. Third parties can intervene at any moment and the
episode can end before the next observation, so a predictor that treats the
fight as a closed bilateral exchange misses both the direction of the external
perturbation and the fact that a later checkpoint may never arrive.

This open structure also explains why the setting has received little systematic
study at the fight level: most esports prediction work targets closed
team-versus-team contests---MOBA match outcomes and player ratings, or
round-based tactical shooters \citep{debois2025pandaskill,hayakawa2025valorant}---or
aggregate player behaviour, while battle-royale analyses have concentrated on
player dynamics or overall survival \citep{port2025caldera,sagong2025hunter}. The
ALGS replay telemetry has exact timestamps, an observable third-party event
stream, and an explicit observation cost, which makes it a stringent testbed for
the system problem above rather than a convenient single-game case study.

A third squad may arrive while the fight is running, intervene against either
side, at a different time, and with a different consequence, without becoming a
stable participant. It may damage one side, knock a player, force a
disengagement, or simply occupy the space through which the fight is moving.
The fight is therefore better characterized as an \emph{externally perturbed
dyadic encounter} than as a conventional closed team-versus-team interaction.
The perturbation is directional and temporal: the same third team can help one
side and hurt the other, and its effect depends on when it arrives.

This structure creates a representation problem. A bilateral table can be
extended with third-team attributes, such as the number of third-party players
nearby, their distance, or their arrival time. Such features describe presence
and proximity, but they do not describe what the third party does to which side.
Two fights with the same third-party presence can have different outcomes
because the intervention is asymmetric, because it arrives at a different
moment, or because it converts an existing advantage into a knock or a kill.
Adding third-team columns to a bilateral table does not, by itself, capture
direction, timing, or consequence.

R2e answers this representation problem. It is an event-conditioned log-odds
correction that preserves the focal bilateral predictor and adds an explicit,
directionally attributed third-party event block: who intervened, against which
side, with what damage, knock or kill, and when. The prediction target remains
the focal bilateral fight; the event block modifies its logit rather than
replacing it with a joint three-team outcome. This keeps the bilateral prior
intact and lets the correction carry only the external perturbation.

Once the representation is fixed, two operational constraints remain, and they
are measured in different units. The first is computation. A high-capacity
tabular predictor, such as TabICLv2 corrected by R2e, answers in seconds per
call; a system that scores every fight at every checkpoint cannot pay that cost
in a live or near-live workflow. The second is information acquisition. A later
checkpoint can carry more evidence about the fight, but the system must wait for
it, and the fight may end before it arrives. Waiting is measured in seconds and,
in our measurements, dominates the online cost by five to six orders of
magnitude. The two constraints cannot be collapsed into a single speed or
accuracy number.

RAAP (Resource-Aware Adaptive Prediction) is a resource-aware predictive system
that integrates event-conditioned prediction enhancement, efficient capability
transfer, and adaptive information acquisition. It does not treat prediction
accuracy, computational efficiency, and observation timing as isolated
objectives. It organizes them into a unified predictive system that adapts how
predictive capability is acquired, deployed, and used.

The argument proceeds in four steps. First, the predictive signal in a
battle-royale fight is carried by the direction of external events, not by
static third-party proximity. Second, the resulting event-aware predictor can be
distilled from a frozen high-capacity teacher into a compact student, making
inference cheap enough to query at every checkpoint. Third, once inference is
cheap, the binding constraint becomes the time needed to acquire the next
observation. Fourth, a parsimonious value gate with a survival guardrail turns
that constraint into a cost-adjusted frontier.

\paragraph{Contributions}
The paper makes three contributions, ordered as the three layers of the
system. To our knowledge, it is the first checkpointed fight-outcome prediction
pipeline evaluated on professional battle-royale (ALGS) replay telemetry---a
non-closed setting with directional third-party intervention and informative
censoring of later checkpoints.
\begin{enumerate}
\item \textbf{C1: Direction-aware predictive enhancement.} R2e preserves the
focal bilateral predictor and adds a directionally attributed event correction
for the externally perturbed dyadic encounter. The event-level representation is
the first in our comparison with a confirmed gain (about $+0.014$ AUC on HGB and
$+0.011$--$0.013$ on the other backbones), whereas static third-party presence
and proximity are not statistically established. The real-versus-sham audit
supports the direction of the effect. R2e is a correction on the focal bilateral
logit, and the setting is the open, non-closed battle-royale fight rather than a
closed bilateral contest.
\item \textbf{C2: Efficient transfer of event-aware capability.} R2e-PCD is the
representation and compute bridge between the high-capacity teacher and the
online policy: it transfers R2e-TabICLv2 supervision to the 32-dimensional TabM
family using a deliberately standard mixture of hard-label and soft-target BCE.
At $k=4$ the
student is within $0.0003$ AUC and $0.0004$ Brier of the teacher, inside the
prespecified margins of AUC 0.005 and Brier 0.003. The online system does not
call the teacher.
\item \textbf{C3: Confidence-gated adaptive observation with a continuation
guardrail.} At $k=4$, the confidence margin is the first-order signal for
whether waiting is worthwhile, and a continuation model acts as a guardrail and
router under informative censoring. At $\lambda=0.0025$ the full policy reaches
$J=0.0160$ and $0.0196$ on Storm Point and E-District, above fixed $k=12$ by
$+0.0047$ and $+0.0047$; at $\lambda=0.005$ it reaches $0.0084$ and $0.0099$,
above fixed $k=12$ by $+0.0144$ and $+0.0119$. The paired 95\% interval against
fixed $k=8$ excludes zero at all 20 $\lambda$ grid points on both maps. A
confidence-only ablation is practically indistinguishable in $J$ (within
0.0008 on Storm Point and 0.0002 on E-District), identifying the confidence
margin as the first-order signal; the continuation term acts as a guardrail that
reduces fallback on Storm Point and as a router between $k=8$ and $k=12$. The
advantage is confirmed on the sealed 366-game holdout: the paired $\Delta J$
against fixed $k=12$ excludes zero in all four map--penalty cells. Fixed $k=12$
remains the accuracy reference; the contribution is a cost-adjusted frontier
that exceeds it over most of the $\lambda$ range.
\end{enumerate}

\paragraph{Organisation}
Section~\ref{sec:related} reviews the relevant lines of work.
Section~\ref{sec:problem} formulates the fight process, the two resources, the
cost-adjusted score, and the evaluation protocol. Section~\ref{sec:stage1}
develops the event-aware representation and R2e, Section~\ref{sec:stage2} the
capability transfer, and Section~\ref{sec:stage3} the adaptive observation
policy. Section~\ref{sec:results} reports the empirical results, and
Section~\ref{sec:discussion} discusses the interpretation, the scope of the
evidence, and the limitations.

% =====================================================================
\section{Related Work}
\label{sec:related}

\paragraph{Esports and battle-royale analytics}
Spatial and tactical analytics have a long history in esports, from movement
and role analysis in MOBAs \citep{drachen2014skill} and sketch-based visual
querying of game states \citep{xenopoulos2022ggviz} to encounter detection and
team behaviour \citep{schubert2016encounter}. Most outcome-prediction work
addresses closed team-versus-team contests, such as match outcomes and player
skill ratings in MOBA titles \citep{debois2025pandaskill} and round outcomes in
tactical shooters \citep{hayakawa2025valorant}. Battle-royale-specific work has
studied player dynamics \citep{port2025caldera} and survival prediction
\citep{sagong2025hunter}, and a companion analysis of the same ALGS corpus
separates spatial persistence, directional movement, and ring-driven
environmental change \citep{wang2026spatial}; the latter models the spatial
process rather than real-time, resource-constrained fight prediction, and uses a
different unit and target. A recent ESWA line applies machine learning and
expert knowledge to gameplay telemetry for fair-play detection
\citep{orlova2026guard}; that task is account-level, whereas ours is fight-level
assessment and sequential observation. Most of this literature is descriptive,
aggregate, or focuses on a single snapshot. Two features of our setting are not
covered by it: the prediction target is a fight rather than a match, and the
information that arrives during the fight is an exogenous third-party stream
rather than a continuation of the two-sided exchange. In addition, a
battle-royale episode is open and can terminate before the next observation
checkpoint (Section~\ref{sec:fight}); outcome prediction at a sequence of
checkpoints with a cost for waiting has, to our knowledge, not been
systematically studied on professional battle-royale telemetry. Survival
prediction is the closest neighbour, but it predicts player or match survival
from aggregate telemetry, not a fight outcome at a sequence of checkpoints with
a cost for waiting.

\paragraph{Tabular foundation models}
TabICL is a tabular foundation model for in-context learning on large data
\citep{qu2025tabicl}; TabICLv2 improves its speed and scalability
\citep{qu2026tabiclv2}. TabM takes a different route to the same problem class,
replacing a single deep tabular network with a parameter-efficient ensemble of
submodels \citep{gorishniy2025tabm}, which keeps inference cheap while remaining
competitive on tabular benchmarks. We use TabICLv2 as the base of the teacher
and TabM in two roles: as a third frozen base to which R2e is attached, and as
the distilled student. Neither model is fine-tuned in the enhancement
experiments. The event layer is fitted on the base model's out-of-fold
probabilities, so it can be attached to a different base without retraining that
base.

\paragraph{Frozen foundation-model wrappers}
A separate line adapts frozen foundation models with lightweight post-hoc
components rather than weight updates. TFM-Retouche learns an input-space
residual adapter for tabular foundation models and improves TabICLv2 on
TabArena-Lite \citep{nguyen2026retouche}; CalArena standardizes post-hoc
calibration across tabular and vision models and shows that smooth, regularized
calibrators are strong defaults \citep{berta2026calarena}. Decoupling is also a
broader expert-system pattern: a physics-informed system separates deterministic
dynamics from stochastic trajectory residuals \citep{luo2026decoupled}; our
version separates a dense bilateral prior from sparse event shocks. Our adapter
differs in two ways: it operates on the log-odds scale with an explicit
event-attribution structure, and its output is consumed by a distillation
procedure and an observation policy rather than only by a static metric. The
contribution is the event-conditioned correction and the chain that carries it
to deployment; the adapter itself is deliberately simple.

\paragraph{Knowledge distillation and efficient deployment}
Knowledge distillation trains a compact student on the softened outputs of a
larger teacher \citep{hinton2015distilling}. The classical argument is that soft
targets carry more information per example than hard labels, because they encode
the teacher's relative preferences rather than a single outcome; the same
argument applies to a probability-valued target, where the teacher's confidence
is part of the supervision. Distillation is also a deployment tool: it moves
accuracy from a model that is expensive per call to one that is cheap, and the
economics depend on how often the teacher must be regenerated relative to how
often the student is queried. TabM's parameter-efficient ensembling is a
complementary route to cheap tabular inference \citep{gorishniy2025tabm}.
Distillation of tabular foundation models into efficient predictors has recently
become a line of its own \citep{jeong2026tfm}, with synthetic-query expansion
and staged anchoring \citep{qin2026gear}; these works optimise the distillation
recipe for general tabular benchmarks. Our distillation loss is deliberately
simple---a task-driven mixture of a hard-label BCE and a soft-target BCE---so
that the empirical question is what is transferred, not how the loss is
designed. What is specific here is the pair that is distilled.
The teacher is not a larger network but a frozen tabular foundation model
corrected by R2e, so the soft labels carry the event-conditioned correction, and
the student input is chosen so that the correction can be expressed at all,
which we test by ablation against a base-only student.

\paragraph{Proper scoring and calibration}
The Brier score \citep{brier1950verification} decomposes into reliability,
resolution and uncertainty \citep{murphy1973new}; calibration assessment and
proper scoring are reviewed by \citet{kull2023calibration}. BiPC calibrates
probabilities bidirectionally under unsupervised domain adaptation
\citep{zhou2025bipc}; our shift is across map builds rather than domains, and we
treat calibration as a proper-scoring property of the fixed correction. Both
consumers in RAAP read the probability level: the distillation target is a
probability, and the cost-adjusted score is defined in Brier units. We
therefore report AUC and Brier together, and we do not treat a ranking gain as
sufficient evidence for a probability gain.

\paragraph{Early classification, sequential stopping and value of information}
Early classification of time series separates the decision of when to predict
from the prediction itself \citep{renault2025early}; TEASER is a two-tier
example that trades earliness against accuracy \citep{schafer2020teaser}.
Recent work learns trigger functions with deep reinforcement learning
\citep{renault2026alert}, derives optimal stopping rules within finite
horizons \citep{ebihara2025firmbound}, studies non-stationary decision costs
\citep{renault2026nonstationary} and end-to-end training
\citep{renault2026dqend}, and examines when early classification is meaningful
\citep{wu2022meaningful}; irregularly sampled series relax the fixed-cadence
assumption \citep{hartvigsen2022stophop}. Recent ESWA work brings the time axis
into model design: structure--efficiency co-design for multivariate time series
\citep{zhou2026tscodesign} and crucial-timestamp guidance for classification
\citep{zhang2024crucial}. Our policy makes a related decision at the observation
layer rather than in the architecture. Two structural differences separate our
setting from standard ECTS. First, observations are exogenous checkpoints rather
than features the system can request: active feature acquisition studies which
feature to request next \citep{aronsson2026afa}, and recent budgeted variants
plan sequential acquisition policies \citep{wang2026libra}; in RAAP the
observations arrive on their own, so the question is whether to wait for the next
checkpoint, not which feature to buy. Second, a later checkpoint may never be
observed because the episode terminates first; this is informative censoring of
the observation sequence \citep{klein2003survival}, not ignorable missingness or
a complete sequence that simply has not been observed yet. Standard ECTS assumes
that the sequence continues to the decision point; RAAP's gate therefore couples
a value signal with a continuation model and a fallback rule. Sequential
analysis \citep{wald1947sequential} and optimal stopping
\citep{peskir2006optimal} provide the language for deciding when to stop
observing, while the value of information \citep{howard1966information} and
metareasoning \citep{russell1991principles,horvitz1988reasoning} motivate the
cost-adjusted score: the expected reduction in loss from one more observation,
compared with its cost; recent decision work shows that a threshold rule on the
value of information is the natural policy form when a plug-in estimate is
available \citep{giacchetta2026voi}. Our contribution is empirical rather than
normative. We estimate the value from source data, freeze the thresholds before
the target read, and then test whether the policy produces useful operating
points.

\paragraph{Stacking and cross-fitting}
R2e is a stacked residual layer \citep{wolpert1992stacked,breiman1996stacked}.
Because the base probabilities are themselves out-of-fold predictions, a naive
second layer can leak information across folds. We use nested game-grouped
cross-fitting on source, and the game is the grouping unit throughout: every
fold and every bootstrap keeps a game's fights together. The same discipline
carries into the distillation protocol, where the teacher labels are outer
out-of-fold probabilities and the student folds are game-disjoint.

\paragraph{Positioning}
Across these lines, the gap this paper addresses is not any single element but a
chain tested on a non-closed setting with informative censoring of later
observations. Event attribution exists in the esports literature, frozen-model
adapters exist in the tabular foundation-model literature, proper scoring is
standard, distillation is a mature deployment tool, and early classification
supplies the decision vocabulary. What is missing is a chain in which an
event-aware fight representation, a distilled predictor, and a state-dependent
observation policy are evaluated together, in a setting where a later checkpoint
may never be observed, and in which inference cost and observation delay are
reported as separate resources rather than collapsed into one score. RAAP's
contribution is that three-stage chain and the evidence that each link holds,
together with the boundaries at which it stops holding.

% =====================================================================
\section{Problem Formulation}
\label{sec:problem}

\subsection{Fight process and checkpoints}
\label{sec:fight}

A fight $i$ is a dyadic encounter between two focal teams, $A$ and $B$. It
starts at game time $s_i$ and ends at $s_i+d_i$, where $d_i$ is its realized
duration. We observe the fight at checkpoints
$k\in\{4,8,12\}$ seconds after $s_i$. At checkpoint $k$, the system has access
to the bilateral state, the event stream up to $s_i+k$, and the
checkpoint-specific exchange features; it does not have access to any event
after $s_i+k$. The prediction target is the fight winner, $y_i=1$ if team~$A$
wins.

The evaluation cohort is $d_i>4$, so every fight is alive at the first
checkpoint. A fight may end before $k=8$ or $k=12$; the system can then only use
the latest checkpoint at which the fight was observed. In survival-analysis
terms this is \emph{informative censoring}: whether a later checkpoint exists is
determined by the fight-duration process, which is related to the outcome being
predicted, rather than by an ignorable sampling mechanism
\citep{klein2003survival}. Treating the absent later observation as ignorable
missing data, or assuming that every sequence reaches the decision point, would
bias both evaluation and policy learning. This informative censoring is the
central constraint of Stage~III: the policy must distinguish waiting that will
be observed from waiting that ends in a fallback.

The corpus spans several game builds (patch versions), which the replay metadata
identify with short codes. The development target partition covers seven
builds---three Storm Point builds (\textit{J66}, \textit{J48}, \textit{J49}) and
four E-District builds (\textit{J48}, \textit{J35}, \textit{J66},
\textit{J77})---while the World's Edge holdout includes builds such as
\textit{hu} and \textit{mu5}. Game rules, combat parameters, and event
attributes can change across builds, so pooling all fights without build
stratification would let the largest builds dominate and could confound
representation and policy comparisons. Development-partition results are
therefore reported equal-weighted over the seven target builds, with per-build
breakdowns where build-specific stability matters
(Section~\ref{sec:res-representation}); source data come from earlier seasons of
the same map cohort and target builds are never used for threshold selection.
Table~\ref{tab:cohorts} records the cohorts and the protocol constants that are
fixed for the rest of the paper.

\begin{table}[!ht]
\centering
\small
\caption{Development cohorts, protocol constants, and teacher out-of-fold
protocols. The evaluation cohort is $d>4$ throughout.}
\label{tab:cohorts}
\begin{tabularx}{\linewidth}{@{}p{0.34\linewidth}X@{}}
\toprule
Item & Value \\
\midrule
Storm Point cohort & 48 games / 1,325 fights \\
E-District cohort & 76 games / 2,157 fights \\
Checkpoints & $k=4,8,12$~s after fight start \\
Evaluation cohort & $d>4$~s \\
Reference penalties & $\lambda=0.0025$ (primary) and 0.005 (secondary) \\
Policy selection & $(\theta,\theta_u)$ from source OOF at each $\lambda$; target scored once \\
Bootstrap & game-level paired, 2,000 resamples \\
Sealed holdout & 366 games; three prespecified reads (Table~\ref{tab:external}, \ref{tab:ni}, \ref{tab:holdout-policy}) \\
\midrule
\multicolumn{2}{@{}l}{\emph{Teacher out-of-fold protocol}}\\
All $k$ & nested OOF: base OOF outer, R2e fitted on an inner OOF \\
\bottomrule
\end{tabularx}
\end{table}

\subsection{Two resources}
\label{sec:resources}

RAAP manages two resources that are measured in different units.

\paragraph{Inference cost}
A high-capacity teacher (TabICLv2 with the R2e correction) has a per-call cost
of seconds. A lightweight student (TabM) answers in microseconds to
milliseconds. Stage~II transfers the teacher's predictive capability to the
student, so that the online system does not need the teacher.

\paragraph{Observation delay}
A later checkpoint can carry more information, but the system must wait for it,
and the fight may end before it arrives. Waiting is measured in seconds and is
the dominant online cost in this system.

The two resources are not converted into a single currency. Inference cost
is reported separately and never enters the score $J(\lambda)$, while
observation delay is compared only across an explicit sweep of the waiting
penalty $\lambda$; the system is evaluated on a two-dimensional surface of
prediction quality and observation delay.

\subsection{Resource-aware objective}
\label{sec:objective}

\begin{figure}[htbp]
\centering
\includegraphics[width=\linewidth]{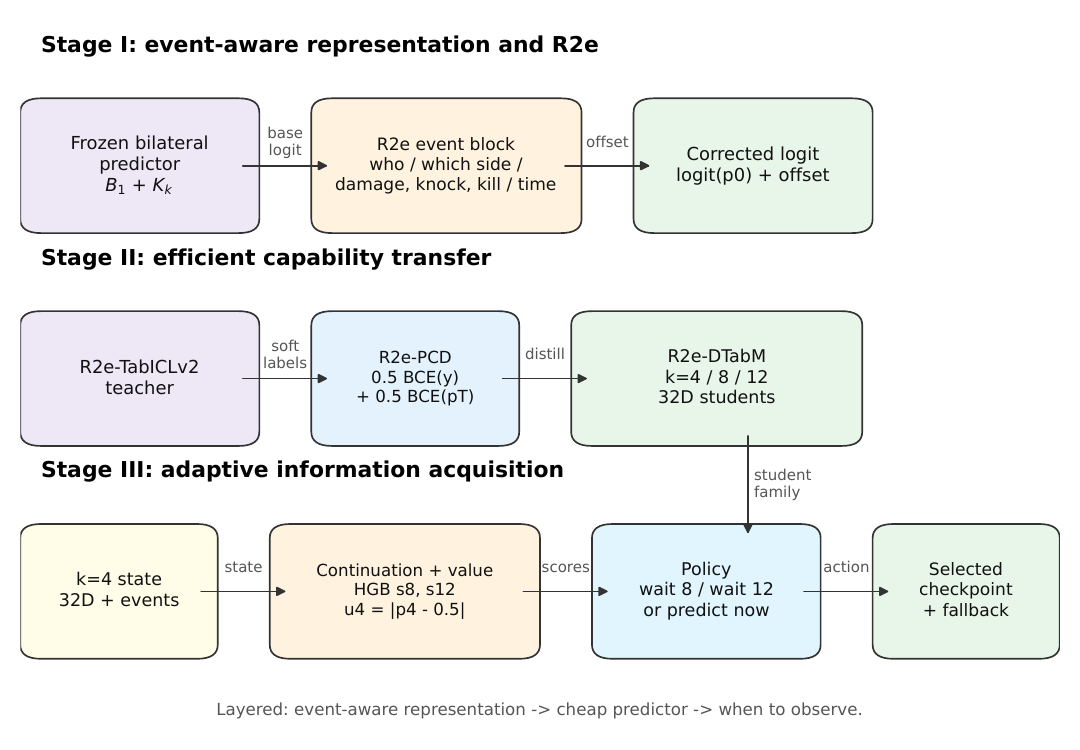}
\caption{RAAP system schematic. Stage~I applies the R2e event correction to the
focal bilateral predictor. Stage~II transfers the corrected capability from the
R2e-TabICLv2 teacher, through the R2e-PCD loss, to a family of 32-dimensional
TabM students at $k=4,8,12$. Stage~III observes the $k=4$ state, computes
continuation scores with an HGB gate and the confidence margin
$u_4=\lvert p_4-0.5\rvert$, and selects wait-8, wait-12, or
predict-now; if the fight ends before the target checkpoint, the policy falls
back to the latest available checkpoint. The stages are layered, not jointly
optimized.}
\label{fig:architecture}
\end{figure}

Let $\theta$ denote the student family and $\pi$ the observation policy. The
design objective is
\begin{equation}
\min_{\theta,\pi}\;\bigl(
\mathbb{E}[L(Y,p_{\theta,\pi})],\;
C_{\mathrm{infer}}(\theta,\pi),\;
T_{\mathrm{wait}}(\pi)
\bigr),
\label{eq:objective}
\end{equation}
where $L$ is the prediction loss, $C_{\mathrm{infer}}$ the online inference
cost, and $T_{\mathrm{wait}}$ the realized observation delay. The representation
is fixed in Stage~I; the objective is optimized over the student family and the
policy. RAAP addresses these objectives with a \emph{layered} design:
\begin{enumerate}
\item Stage~I chooses the event-aware representation and the R2e correction.
\item Stage~II transfers that capability to a low-cost student family.
\item Stage~III chooses the observation checkpoint on that family.
\item The system is evaluated on the joint resource-performance surface.
\end{enumerate}
We therefore call RAAP a \emph{three-stage layered framework}, not an
end-to-end jointly optimized controller. Figure~\ref{fig:architecture} shows
the three stages and the interface between them.

\subsection{Cost-adjusted score}
\label{sec:j}

Stage~II lowers the online inference cost to microseconds per fight, five to
six orders of magnitude below the observation wait; once the student family is
fixed at Stage~III, the operative trade-off is between prediction quality and
waiting time, with inference cost reported separately
(Section~\ref{sec:res-resources}).

For a policy $\pi$ and a waiting penalty $\lambda$ (Brier units per second),
\begin{equation}
J(\lambda)=\mathrm{Brier}(k{=}4)-\mathrm{Brier}(\pi)
-\lambda\,\mathbb{E}[T_{\mathrm{wait}}(\pi)].
\label{eq:j}
\end{equation}
$\lambda$ is a \emph{Brier-equivalent waiting penalty} that lets us compare
policies at a stated wait budget. $J(\lambda)$ is a sensitivity frontier, in the
spirit of an ROC curve: it exposes the operating points, and a reader can read
off the $\lambda$ that matches their latency tolerance.

$T_{\mathrm{wait}}$ is the actual elapsed time from $k=4$ to the selected
checkpoint or to the fight end, whichever comes first. For fight $i$ with
realized duration $d_i$ and policy target checkpoint $c_i\in\{4,8,12\}$,
\begin{equation}
T_{\mathrm{wait},i}=
\begin{cases}
0, & c_i=4,\\[2pt]
\max\{0,\min(d_i,c_i)-4\}, & c_i\in\{8,12\}.
\end{cases}
\label{eq:wait}
\end{equation}
A fight that decides to wait but ends at 6~s counts 2~s, not 0. The expectation
$\mathbb{E}[T_{\mathrm{wait}}]$ is the mean over the initial $d>4$ cohort,
including zeros for non-waiters and elapsed time for fights that end before the
target checkpoint. This is the definition used by every policy comparison and
by the paired bootstrap in Section~\ref{sec:results}.

\subsection{Evaluation protocol}
\label{sec:protocol}

\begin{itemize}
\item Unit: fight, clustered by game.
\item Confidence intervals: game-level paired bootstrap with at least 2,000
resamples.
\item Policies are compared on the same starting cohort ($d>4$).
\item Thresholds are selected on source out-of-fold predictions; target labels
are not used for threshold selection or tuning. The target cohort is used for
retrospective evaluation (Section~\ref{sec:scope}).
\item The 366-game holdout is read three times under prespecified protocols:
R2e prediction (Table~\ref{tab:external}), $k=4$ capability transfer
(Table~\ref{tab:ni}), and the Stage~III policy (Table~\ref{tab:holdout-policy}).
Policy thresholds are selected on source out-of-fold predictions and frozen
before the holdout read; the development target cohort supplies the operating
points used in Sections~\ref{sec:res-voi}--\ref{sec:res-policy}.
\end{itemize}

% =====================================================================
\section{Stage I: Event-Aware Predictive Representation and Enhancement}
\label{sec:stage1}

Stage~I addresses the representation problem: how should a fight predictor
represent third-party activity so that the direction, timing, and consequence
of an intervention are available to the model? The stage has three parts: a
formal description of the externally perturbed dyadic encounter, the R2e
correction, and a representation comparison that isolates event-level direction
from static presence and proximity.

\subsection{Externally perturbed dyadic encounters}
\label{sec:dyad}

A fight is a dyadic encounter between two focal teams, $A$ and $B$, observed at
checkpoints $k\in\{4,8,12\}$ (Section~\ref{sec:fight}). The prediction target
is $y_i=1$ if $A$ wins. At checkpoint $k$, the system has access to the
bilateral state $B_1$, the checkpoint exchange block $K_k$, the bilateral
asymmetry block $A$, and the event stream up to $s_i+k$; it does not have
access to any event after $s_i+k$.

A third-party event at time $\tau\in[s_i,s_i+k]$ is an event whose actor is not
$A$ or $B$ and whose target is one of them. We aggregate damage, knocks, and
kills by target side, and record the time to the first event and the event
count. The event block $E_{i,k}$ is the resulting 12-dimensional summary. The
definition is exchange-symmetric: swapping $A$ and $B$ swaps the side-specific
features and flips the label. This is a property of the attribution, not an
assumption about the learner.

The event block summarizes what a third team did to the two focal teams inside
the observation window: damage, knocks, kills, timing, and count. The third
team's own state and objectives are outside its scope, and the object of
prediction remains the dyadic fight.

\subsection{R2e: directionally attributed event correction}
\label{sec:r2e}

The base predictor is frozen. At checkpoint $k$, it produces a bilateral prior
$p^{0}_{i,k}$ from the dense state $B_1$ and the checkpoint exchange block
$K_k$. R2e adds a low-dimensional log-odds offset:
\begin{equation}
\mathrm{logit}\bigl(p^{\mathrm{corr}}_{i,k}\bigr)
=\mathrm{logit}\bigl(p^{0}_{i,k}\bigr)
+w_k^{\top}\bigl[X^{\mathrm{int}}_{i,k};A_{i,k};E_{i,k}\bigr]+b_k,
\label{eq:r2e}
\end{equation}
where $X^{\mathrm{int}}_{i,k}=[B_1;K_k]$ is the intrinsic state block that also
produces the base logit, $A$ the bilateral asymmetry block, and $E$ the
12-dimensional third-party event block. The base
logit is held as a fixed offset; only $w_k,b_k$ are fitted, on source
out-of-fold base probabilities. The correction is a modular layer: it can be
attached to a different base without changing that base's weights. The L2
penalty shrinks the correction toward the prior when events are absent, and the
offset form prevents a single event from moving a fight across the whole
probability range.

R2e preserves the focal bilateral predictor and estimates a correction to its
logit from the measured interventions. It asks how the external interventions
that have already occurred change the probability that one of the two focal
teams wins the ongoing fight.

\subsection{Representation comparison: static pressure vs event-level intervention}
\label{sec:representation}

The representation argument is empirical. We compare three nested
representations at $k=4$, all on the same source/target protocol:
\begin{enumerate}
\item a bilateral representation with static third-party presence, $B_1$, which
includes \texttt{tp100/200/300}, the counts of third-party players within 100,
200, and 300~m at fight start;
\item the same representation plus static asymmetric pressure:
$r_{\mathrm{diff}}$ (the difference in each side's distance to the nearest
third team), $\mathrm{arr}_{\mathrm{diff}}$ (an arrival-time proxy), and ring
position;
\item the event-level R2e representation, which adds the directionally
attributed event block $E$.
\end{enumerate}
Table~\ref{tab:representation} summarizes the comparison. We write $M_1$ and
$M_2$ for the linear models on representations 1 and 2, and
$\mathrm{HGB}_1$ and $\mathrm{HGB}_2$ for the corresponding HGB models, so
that $B_1$ and $B_2$ keep naming the feature blocks.

\begin{table}[!ht]
\centering
\footnotesize
\setlength{\tabcolsep}{4pt}
\caption{Representation comparison at $k=4$. The middle row is a static
third-party pressure representation, not a full three-team identity or state
model; the comparison isolates directional event content from static presence
and proximity. The baseline already contains static third-party presence counts
(\texttt{tp100/200/300}), so ``bilateral'' here means a bilateral model with
third-party presence counts, not a model blind to third parties.}
\label{tab:representation}
\begin{tabularx}{\linewidth}{@{}>{\raggedright\arraybackslash}p{0.30\linewidth}>{\raggedright\arraybackslash}p{0.28\linewidth}>{\raggedright\arraybackslash}X@{}}
\toprule
Representation & What it encodes & $\Delta$AUC \\
\midrule
Bilateral + static third-party\newline presence ($B_1$; \texttt{tp100/200/300})
& whether third parties are\newline near at fight start & baseline \\
+ static asymmetric pressure\newline ($r_{\mathrm{diff}}$, $\mathrm{arr}_{\mathrm{diff}}$, ring position)
& distance/arrival asymmetry,\newline no event direction
& $+0.0013$ to $+0.0064$, CIs cross 0; average $+0.0040$ \\
+ event-level directional\newline intervention (R2e)
& who intervened, against which\newline side, damage/knock/kill, timing
& $+0.0143$ $[+0.0094,+0.0191]$ (HGB); $+0.0133$ (TabICLv2); $+0.0114$ (TabM) \\
\bottomrule
\end{tabularx}
\end{table}

The static-pressure extension is directionally consistent but not
statistically established. In the linear structured comparison, the difference
between the intrinsic model and the model with static asymmetric pressure
ranges from $-0.0004$ to $+0.0029$ AUC, and every interval crosses zero. In the
HGB feature-block ablation, the difference between $\mathrm{HGB}_2$ and
$\mathrm{HGB}_1$ ranges from
$+0.0013$ to $+0.0064$, with an average of $+0.0040$, and every interval again
crosses zero. The point estimates are positive in most builds, so the proxy is
not uninformative; but the evidence does not establish a gain. We describe it
as directionally consistent but not statistically established, not as evidence
that third-party pressure is irrelevant.

The event-level representation is the first representation with a confirmed
gain. R2e adds $+0.0143$ $[+0.0094,+0.0191]$ AUC on HGB, $+0.0133$
$[+0.0082,+0.0175]$ on TabICLv2, and $+0.0114$ $[+0.0060,+0.0166]$ on TabM.
A real-versus-sham audit, which permutes the event-to-team assignment while
keeping counts and timing, gives $+0.0142$ $[+0.0092,+0.0192]$. The gain is
therefore attributable to the direction of the intervention rather than to the
presence of activity. This is the empirical justification for R2e: what matters
is not that a third party is near, but what it does to which side.

The comparison isolates the incremental value of directional event content over
the static presence and proximity already present in $B_1$; cross-backbone and
sham validations are reported in Section~\ref{sec:res-representation}.

% =====================================================================
\section{Stage II: Efficient Capability Transfer}
\label{sec:stage2}

Stage~II asks whether the event-aware capability can be moved from the
expensive teacher to a cheap student, so that Stage~III can query a predictor
at every checkpoint without calling the teacher. It is a representation and
compute bridge rather than a new distillation algorithm: the training loss is
deliberately standard, and the empirical question is whether the
event-conditioned correction survives compression into a 32-dimensional input at
online cost. The stage has four components:
a teacher that produces out-of-fold soft labels, a student family trained on
those labels, the representational condition for the transfer, and a cost
account.

\subsection{Teacher and soft labels}
\label{sec:teacher}

The teacher is TabICLv2 corrected by R2e (R2e-TabICLv2). For each source fight,
the soft label is the teacher's out-of-fold corrected probability. The teacher
that produces a fight's label never saw that fight's game.

All checkpoints use the nested OOF protocol (Table~\ref{tab:cohorts}, bottom
panel): the base OOF is outer and R2e is fitted on an inner OOF, so the
correction for a fight is always fitted on rows that the base model did not see.
Target evaluation uses real labels.

\subsection{Student family}
\label{sec:student}

The student is a 32-dimensional TabM with input
\begin{equation}
X^{\mathrm{full}}_{i,k}=\bigl[B_1;K_k;A;E_{i,k}\bigr],
\label{eq:input}
\end{equation}
$M=16$ submodels, $d_{\mathrm{block}}=512$, three blocks, and dropout 0.1. The
training loss mixes hard labels and teacher soft labels:
\begin{equation}
\mathcal{L}=(1-\lambda_d)\,\mathrm{BCE}(y,p^{S})
+\lambda_d\,\mathrm{BCE}\bigl(\mathrm{clip}(p^{T}),p^{S}\bigr),
\label{eq:distill}
\end{equation}
with $\lambda_d=0.5$ and the mean taken over the $M$ submodels. We refer to
this distillation procedure as R2e-PCD and to the resulting checkpoint-specific
students as R2e-DTabM. Training uses
AdamW (learning rate $2\times10^{-3}$, weight decay $3\times10^{-4}$), batch
size 512, at most 40 epochs, patience 8, and early stopping on a 10\%
game-held-out split using real-label AUC. Folds are five-fold game-grouped with
seed 20261206.

The $k=4$, $k=8$, and $k=12$ students are \emph{separate models}, not a
shared-parameter temporal network. This is a deliberate design choice: the
system needs a predictor at each checkpoint, and the data at each checkpoint has
a different survival-selected cohort.

\subsection{Representational condition for transfer}
\label{sec:32d}

With a 17-dimensional base-only input, the same loss and teacher leave a large
gap to the teacher (Table~\ref{tab:17d}): $\Delta$AUC is $-0.0119$
$[-0.0197,-0.0051]$ on Storm Point and $-0.0124$ $[-0.0185,-0.0066]$ on
E-District, with $\Delta$Brier $+0.0085$ and $+0.0075$. In the development
comparison, the 17D student also does not exceed the plain TabM+R2e baseline. With the
32-dimensional full input, the student approaches the teacher at $k=2$ and
$k=4$ (Table~\ref{tab:distillablation}) and is within the non-inferiority
margins on the development cohort (Table~\ref{tab:seed}). Distillation cannot
create information that the input cannot express. The 32-dimensional input adds
the three-dimensional asymmetry block $A$ and the 12-dimensional event block
$E$; the static-pressure comparison (Table~\ref{tab:representation}) shows that
static asymmetry alone ($M_2-M_1$, $\mathrm{HGB}_2-\mathrm{HGB}_1$) is not
statistically established, so the effective addition is the directionally
attributed event content. The 17D result establishes the representational
condition for the transfer.

\begin{table}[htbp]
\centering
\small
\caption{17D base-only student versus the frozen teacher at $k=4$ on the
development cohort (seed 0). Paired differences are student minus teacher with
95\% game-level bootstrap intervals. The 17D student reaches AUC
0.9124/0.9004 against the teacher's 0.9241/0.9128 (SP/ED); the 32D student is
non-inferior on the same cohort (Table~\ref{tab:seed}).}
\label{tab:17d}
\begin{tabular}{@{}lrr@{}}
\toprule
Map & $\Delta$AUC [95\% CI] & $\Delta$Brier [95\% CI] \\
\midrule
SP & $-0.0119$ $[-0.0197,-0.0051]$ & $+0.0085$ $[+0.0031,+0.0148]$ \\
ED & $-0.0124$ $[-0.0185,-0.0066]$ & $+0.0075$ $[+0.0031,+0.0117]$ \\
\bottomrule
\end{tabular}
\end{table}

\begin{table}[htbp]
\centering
\small
\caption{Representation condition for transfer on the development partition
(seven builds, equal weight; AUC / Brier). ``Student'' is the 32-dimensional
full input $B_1+K_k+A+E$. These are development-partition point estimates; the
sealed-holdout non-inferiority test is in Table~\ref{tab:ni}.}
\label{tab:distillablation}
\begin{tabular}{@{}lccc@{}}
\toprule
Model & $k=1$ & $k=2$ & $k=4$ \\
\midrule
Teacher (R2e-TabICLv2) & 0.8934 / 0.1326 & 0.9024 / 0.1275 & 0.9181 / 0.1162 \\
Student, 32D & 0.8909 / 0.1350 & 0.9025 / 0.1274 & 0.9179 / 0.1157 \\
TabM+R2e & 0.8884 / 0.1377 & 0.9001 / 0.1289 & 0.9171 / 0.1163 \\
TabM, no distillation & 0.8906 / 0.1350 & 0.9016 / 0.1272 & 0.9170 / 0.1170 \\
\bottomrule
\end{tabular}
\end{table}

At $k=2$ and $k=4$ the 32D student matches the teacher within noise; at $k=1$
it is 0.0025 AUC below. Against plain TabM+R2e, the point-estimate gain is
$+0.0025$ at $k=1$, $+0.0024$ at $k=2$, and $+0.0008$ at $k=4$. The transfer
also carries the teacher's calibrated probability, not only its ranking: the
student reaches Brier $0.1157$ against $0.1163$ for TabM+R2e and $0.1170$ for
undistilled TabM on the development partition (Table~\ref{tab:distillablation}).

\subsection{Cost accounting}
\label{sec:stage2cost}

Stage~II has two cost components. The \emph{offline} cost is teacher OOF
generation and soft-label creation. It is paid once per teacher refresh and is
amortized over student refreshes and target batches. The \emph{online} cost is
student inference. On the development batch, a TabM forward pass is about 3~ms
for 1,325 rows, excluding data preparation.

The teacher is never called online in the deployed path. The student refresh
(five-fold OOF plus full fit) is about 22.4~s for Storm Point at $k=4$ when the
teacher labels are cached.

% =====================================================================
\section{Stage III: Adaptive Information Acquisition}
\label{sec:stage3}

Stage~III answers the information question: given the cheap event-aware
predictor at $k=4$, when is another observation worth its wait? The policy is
built on the student family of Stage~II, but the gate is a separate auxiliary
model. The motivation is the duration gradient of Section~\ref{sec:res-horizon}:
short fights are largely decided at $k=4$, while the long fights that dominate
the shared errors are still uncertain at that checkpoint, so the value of
another observation is state dependent. We refer to the resulting policy as a
confidence-gated policy with a continuation guardrail: the confidence term
decides whether to wait, and the continuation term checks whether the next
checkpoint is likely to be observable and, if so, whether it should be $k=8$ or
$k=12$.

\subsection{State, continuation, and value}
\label{sec:gate}

At $k=4$, the system observes the 32-dimensional state and computes three
quantities from it:
\begin{equation}
s_8=\Pr(d>8\mid X_{\le 4}),\quad
s_{12}=\Pr(d>12\mid X_{\le 4}),\quad
p_4=\Pr(y=1\mid X_{\le 4}).
\label{eq:gate}
\end{equation}
The two survival scores come from an auxiliary HGB continuation model; $p_4$
comes from the Stage~II student. The continuation model is trained on source
data with game-grouped OOF; target scores come from a full-source fit and never
see target labels. It is an auxiliary model, not a TabM head; the system is a
hybrid by design. Its role is tied to the informative censoring of
Section~\ref{sec:fight}: a later checkpoint exists only if the fight survives to
it, and the continuation scores estimate that availability before the system
commits to waiting.

Waiting has value only if the current prediction could change. We summarize
this with the confidence margin
\begin{equation}
u_4=\lvert p_4-0.5\rvert .
\label{eq:margin}
\end{equation}
A small $u_4$ means the fight is still undecided, so another checkpoint may move
the prediction; a large $u_4$ means the current evidence is already decisive,
so waiting is unlikely to buy much. The margin is a transparent, model-free value proxy; a learned expected-gain
regressor is left to future work (Section~\ref{sec:limitations}).

\subsection{Action space and policy}
\label{sec:policy}

The policy waits only when the prediction is still uncertain \emph{and} the
fight is likely to survive to a later checkpoint:
\begin{equation}
c_i=
\begin{cases}
12, & u_4<\theta_u\ \text{and}\ s_{12}\ge \theta,\\
8, & u_4<\theta_u\ \text{and}\ s_{12}<\theta\ \text{and}\ s_8\ge \theta,\\
4, & \text{otherwise},
\end{cases}
\label{eq:policy}
\end{equation}
where $c_i$ is the target checkpoint. The pair $(\theta,\theta_u)$ is
map-specific and selected on source OOF under $\lambda$. The survival-only
design is the special case $\theta_u=1$ (wait regardless of confidence); the
confidence-only baseline sets $\theta=0$ and targets 12, so the survival
condition is inactive.

We also evaluate a \emph{two-step} variant: after choosing 12 at $k=4$, the
policy stops at $k=8$ and uses $p_8$ when $\lvert p_8-0.5\rvert\ge\tau_8$. It is
an ablation, not the main system. The main policy makes one decision at $k=4$
and does not re-decide later; the two-step variant is the only place where a
second decision is evaluated.

\subsection{Fallback semantics}
\label{sec:fallback}

If the fight ends before the target checkpoint, the policy uses the
\emph{latest available checkpoint prediction}:
\begin{itemize}
\item target 12, fight ends in $(8,12]$: use $p_8$ if the $k=8$ observation
exists, otherwise $p_4$;
\item target 8 or 12, fight ends at or before 8: use $p_4$;
\item target 12, fight survives: use $p_{12}$.
\end{itemize}
The system does \emph{not} compute a terminal-state prediction at fight end.
That would be a different deployment mode and is not evaluated here.

\subsection{Policy evaluation}
\label{sec:policyeval}

For each policy, we report AUC and Brier at the selected checkpoint,
$J(\lambda)$ at the stated penalty, mean realized wait,
\emph{action share} (decided to wait), \emph{reached target} (actually observed
at the target checkpoint), \emph{fallback share} (decided to wait but ended
before the target), and online inference cost counted from the actual call path.

The fixed-checkpoint baselines ($k=4$, $k=8$, $k=12$) use the same cohort and
the same fallback rule. Fixed $k=12$ is a \emph{fixed maximum-horizon policy}:
it waits for $k=12$ whenever the fight is still running and falls back to the
latest available checkpoint when the fight ends earlier. It is executable
online, because fight termination is observed rather than known in advance; it
does not need the realized duration to select its target. What it lacks is
state dependence: the target horizon never changes with the observed $k=4$
state. It therefore serves as the accuracy reference of the fixed-horizon family.

The adaptive family is evaluated in four variants: \emph{survival-only}
($\theta_u=1$, the continuation-only design), \emph{confidence-only}
($\theta=0$, wait to 12 when the prediction is uncertain), \emph{value-aware}
(both terms), and the \emph{two-step} ablation. For every $\lambda$, the pair
$(\theta,\theta_u)$ is selected on source OOF by net $J$ and then applied once
to the target cohort. We sweep $\lambda$ from 0.0005 to 0.01.

% =====================================================================
\section{Results}
\label{sec:results}

This section is organised by seven questions. All numbers use the evaluation
protocol of Section~\ref{sec:problem}: the wait definition of
Eq.~\eqref{eq:wait}, the latest-available fallback, and the same-$\lambda$
cost-adjusted score. Policy thresholds are selected on source OOF; the target
cohort is evaluated once.

\subsection{Does the event-aware representation improve prediction?}
\label{sec:res-representation}

Table~\ref{tab:representation} and Section~\ref{sec:representation} report the
representation comparison. Static third-party presence and asymmetric proximity
are directionally consistent but not statistically established: the linear
M2$-$M1 difference ranges from $-0.0004$ to $+0.0029$, and the
$\mathrm{HGB}_2-\mathrm{HGB}_1$ difference from $+0.0013$ to $+0.0064$, with
every interval crossing zero. The
event-level representation is the first with a confirmed gain: $+0.0143$
$[+0.0094,+0.0191]$ on HGB, $+0.0133$ $[+0.0082,+0.0175]$ on TabICLv2, and
$+0.0114$ $[+0.0060,+0.0166]$ on TabM. The real-versus-sham audit gives
$+0.0142$ $[+0.0092,+0.0192]$, so the gain follows the direction of the
intervention rather than the presence of activity. Cross-backbone transfer and
the sham audit therefore support the representation claim, while the
static-pressure comparison shows that the gain is not explained by third-party
presence or proximity alone.

\subsection{Does the correction transfer across backbones and reach the decision layer?}
\label{sec:res-transfer}

The representation claim has three supporting tests: the correction must survive
a change of backbone, it must be attributable to event direction rather than to
activity, and it must reach the decision layer without re-tuning the policy.

\paragraph{Cross-backbone}
Table~\ref{tab:crossbackbone} reports the equal-weight gain at $k=4$ on three
bases. R2e adds $+0.0143$ $[+0.0094,+0.0191]$ to HGB, $+0.0133$
$[+0.0082,+0.0175]$ to TabICLv2, and $+0.0114$ $[+0.0060,+0.0166]$ to TabM
used as a third base. The matched-cohort point estimates are $+0.0138$,
$+0.0132$ and $+0.0137$; they agree with the equal-weight estimates for HGB and
TabICLv2 and are consistent in sign and magnitude for TabM, whose interval is
computed on its full $d>k$ cohort. The correction is refitted on each base's
out-of-fold probabilities; the coefficients are not shared.

\begin{table}[htbp]
\centering
\footnotesize
\caption{Cross-backbone R2e gain at $k=4$. The equal-weight protocol uses the
seven development builds; the matched-cohort columns place the three bases on
the same 3,482 rows. HGB and TabICLv2 are separate bases with R2e refitted on
each base's source OOF; TabM is a third base here, not the distilled student of
Stage~II. The TabM equal-weight interval is computed on its full $d>k$ cohort;
its matched-cohort point estimate is $+0.0137$.}
\label{tab:crossbackbone}
\begin{tabular}{@{}lcccc@{}}
\toprule
Base & $\Delta$AUC & 95\% CI & Matched $\Delta$AUC & Matched $\Delta$Brier \\
\midrule
HGB & $+0.0143$ & $[+0.0094,+0.0191]$ & $+0.0138$ & $-0.0080$ \\
TabICLv2 & $+0.0133$ & $[+0.0082,+0.0175]$ & $+0.0132$ & $-0.0085$ \\
TabM (third base) & $+0.0114$ & $[+0.0060,+0.0166]$ & $+0.0137$ & $-0.0090$ \\
\bottomrule
\end{tabular}
\end{table}

\paragraph{Real versus sham}
The sham permutes the event-to-team assignment while keeping counts and timing.
Table~\ref{tab:sham} reports the paired real-minus-sham difference. The
correctly attributed event adds $+0.0142$ $[+0.0092,+0.0192]$ over the sham on
average. Five of the seven builds have an interval that excludes zero; the two
exceptions are SP J49 and ED J66, the latter only marginally. The sham is not
zero, because a misattributed event still carries a weak activity signal, but
the real attribution accounts for most of the gain. This rules out the
interpretation that any ``an event happened'' feature would do.

\paragraph{Frozen decision layer}
The corrected probability is fed into the expected-value-of-waiting (EVW)
policy without re-estimating its threshold. We write E0 for the base
predictor, E1 for the predictor with R2e, and E2 for the variant that
re-estimates the EVW threshold on the corrected source OOF.
Table~\ref{tab:evw} reports the result. At budget $B=2$~s, E1 reduces
Brier loss by $-0.0067$ $[-0.0097,-0.0036]$; at $B=4$~s, by $-0.0083$
$[-0.0115,-0.0050]$. The mean observation time changes by $+0.026$~s at $B=2$~s
and $-0.027$~s at $B=4$~s, so the gain is not bought by waiting longer. E2 does
not improve the Pareto trade-off and is kept as a negative control.

\begin{table}[htbp]
\centering
\small
\caption{Frozen expected-value-of-waiting (EVW) integration: E0 (base) versus
E1 (R2e) at the two prespecified budgets. Equal weight over seven builds;
paired game-cluster bootstrap. $\Delta$time is the change in mean observation
time; positive means E1 waits longer.}
\label{tab:evw}
\begin{tabular}{@{}lrrrr@{}}
\toprule
Budget $B$ & E0 Brier & E1 Brier & $\Delta$Brier [95\% CI] & $\Delta$time (s) \\
\midrule
2~s & 0.1313 & 0.1245 & $-0.0067$ $[-0.0097,-0.0036]$ & $+0.026$ \\
4~s & 0.1249 & 0.1166 & $-0.0083$ $[-0.0115,-0.0050]$ & $-0.027$ \\
\bottomrule
\end{tabular}
\end{table}

\paragraph{First external read}
The first read of the sealed 366-game holdout evaluates R2e prediction and
frozen-EVW transfer on the 330 applicable games. The 366 games are 134 Storm
Point, 110 E-District, 86 World's Edge, and 36 Olympus; Olympus lies outside
the three map environments and enters no read, which leaves the 330 applicable
games. Within those games the read covers the 3,707 Storm Point and 3,106
E-District fights that last longer than 4~s and carry a valid ring-margin frame
at $k=4$; the Stage~III read uses the same analysis population
(Table~\ref{tab:holdout-policy}). Table~\ref{tab:external}
reports the four strata. At $k=4$ the Brier gain is $-0.0051$ on Storm Point,
$-0.0050$ on E-District, $-0.0084$ on World's Edge \textit{hu}, and $-0.0075$ on
the \textit{mu5} cold start; all four intervals exclude zero. The equal-weight
gain is $-0.0060$ over the three map environments. This is the first of three
prespecified analyses of the same holdout; the second is the $k=4$ capability
transfer (Table~\ref{tab:ni}), and the third is the Stage III confirmation
(Table~\ref{tab:holdout-policy}).

\begin{table}[htbp]
\centering
\scriptsize
\setlength{\tabcolsep}{2pt}
\caption{First read of the sealed 366-game holdout: R2e prediction at $k=4$.
T0 is TabICLv2, T1 is TabICLv2$+$R2e; the $\Delta$Brier column is T1$-$T0.
WE is World's Edge. $n$ is the number of fights longer than 4~s with a valid
ring-margin frame at $k=4$. This is the first of three prespecified analyses of
the same holdout.}
\label{tab:external}
\begin{tabular}{@{}lrrrrrr@{}}
\toprule
Stratum & Games & $n$ & T0 AUC & T1 AUC & T0 Brier & $\Delta$Brier [95\% CI] \\
\midrule
SP \textit{mu2} & 134 & 3,707 & 0.9114 & 0.9187 & 0.1200 & $-0.0051$ $[-0.0076,-0.0028]$ \\
ED \textit{mu1} & 110 & 3,106 & 0.9055 & 0.9129 & 0.1244 & $-0.0050$ $[-0.0082,-0.0019]$ \\
WE \textit{hu} & 24 & 720 & 0.9070 & 0.9197 & 0.1240 & $-0.0084$ $[-0.0149,-0.0023]$ \\
WE \textit{mu5} & 62 & 1,731 & 0.9240 & 0.9339 & 0.1108 & $-0.0075$ $[-0.0111,-0.0039]$ \\
\midrule
Equal-weight (3 maps) & -- & 9,264 & -- & -- & -- & $-0.0060$ \\
\bottomrule
\end{tabular}
\end{table}

Table~\ref{tab:external-evw} reports the decision layer on the same read. At
budget $B=4$~s, E1 reduces loss on all three maps ($-0.0051$ Storm Point,
$-0.0049$ E-District, $-0.0080$ World's Edge); all intervals exclude zero. At
$B=2$~s, Storm Point and World's Edge exclude zero, while E-District is
borderline ($-0.0032$ $[-0.0065,+0.0002]$). The mean observation time changes
by at most 0.08~s.

\subsection{Does the student preserve the teacher at $k=4$?}
\label{sec:res-ni}

\begin{figure}[htbp]
\centering
\includegraphics[width=\linewidth]{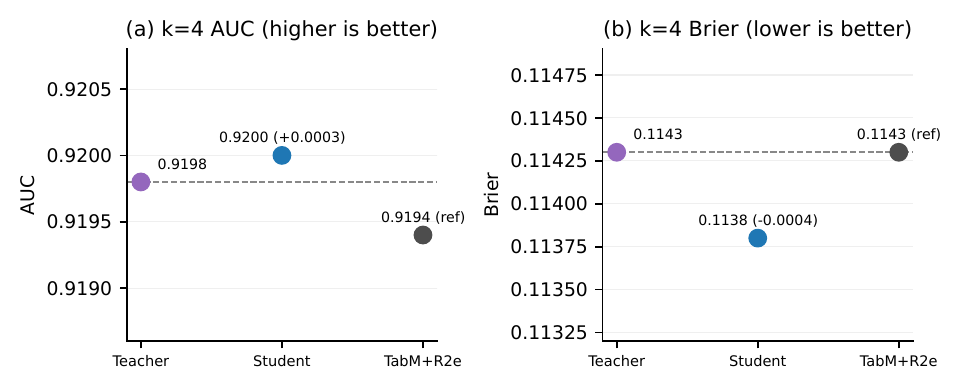}
\caption{Capability transfer at $k=4$. Teacher, distilled student, and the
TabM+R2e reference on the sealed holdout. The student matches the teacher
within the prespecified margins; the figure is a point-estimate view and does
not replace the paired intervals in Table~\ref{tab:ni}. Point estimates are
shown at four decimals, with paired differences computed from unrounded
predictions; \emph{ref} marks the TabM+R2e reference marker.}
\label{fig:transfer}
\end{figure}

The $k=4$ student is non-inferior to the teacher within the prespecified
deployment tolerances (Table~\ref{tab:ni}; Figure~\ref{fig:transfer} gives
the point estimates). The non-inferiority rule is
\begin{equation}
\mathrm{LCB}_{5\%}(\Delta\mathrm{AUC})>-0.005
\quad\text{and}\quad
\mathrm{UCB}_{95\%}(\Delta\mathrm{Brier})<0.003,
\label{eq:ni}
\end{equation}
from a paired game-cluster bootstrap. The claim is non-inferiority within deployment tolerances.

The student's advantage is probability calibration rather than a large AUC
margin. On the development partition, the 32D student reaches Brier 0.1157
against 0.1170 for TabM without distillation and 0.1163 for TabM+R2e, while
AUC is within 0.0009 (Table~\ref{tab:distillablation}). The transfer therefore
preserves the teacher's calibrated event-aware probability, not only its
ranking.

\begin{table}[htbp]
\centering
\scriptsize
\setlength{\tabcolsep}{2pt}
\caption{$k=4$ capability transfer on the sealed 366-game holdout (330
applicable games, $n=9{,}264$ fights across three maps). Entries are AUC /
Brier for the student and teacher, and paired differences with 95\% intervals. Negative $\Delta$Brier favours the student.
The decision column applies the rule in Eq.~\eqref{eq:ni}. The $k=2$ and $k=1$
columns are earlier-checkpoint sensitivity analyses outside the $k=4/8/12$
operating range. The TabM+R2e point estimate shown in
Figure~\ref{fig:transfer} is a reference marker and is not part of the
non-inferiority decision, so it is not tabulated here.}
\label{tab:ni}
\resizebox{\linewidth}{!}{%
\begin{tabular}{@{}lccc@{}}
\toprule
 & $k=4$ primary & $k=2$ secondary & $k=1$ sensitivity \\
\midrule
Student AUC & 0.9200 & 0.9039 & 0.8905 \\
Student Brier & 0.1138 & 0.1254 & 0.1342 \\
Teacher AUC & 0.9198 & 0.9045 & 0.8932 \\
Teacher Brier & 0.1143 & 0.1251 & 0.1325 \\
$\Delta$AUC [95\% CI] & $+0.0003$ $[-0.0008,+0.0013]$ & $-0.0007$ $[-0.0020,+0.0007]$ & $-0.0027$ $[-0.0045,-0.0009]$ \\
$\Delta$Brier [95\% CI] & $-0.0004$ $[-0.0013,+0.0004]$ & $+0.0003$ $[-0.0007,+0.0013]$ & $+0.0017$ $[+0.0005,+0.0030]$ \\
Decision & non-inferior & pass & pass (marginal) \\
\bottomrule
\end{tabular}}
\end{table}

The sealed-holdout read is single-seed, so we also vary the student/fold seed
on the development cohort (three seeds; the holdout is not re-read).
Table~\ref{tab:seed} reports the student-minus-teacher differences. The largest
AUC deficit is 0.0017 and the largest Brier increase is 0.0008, both well inside
the prespecified margins; the holdout read remains the single prespecified
confirmation.

\subsection{How does early predictability vary across realized fight
durations?}
\label{sec:res-horizon}

\begin{figure}[htbp]
\centering
\includegraphics[width=\linewidth]{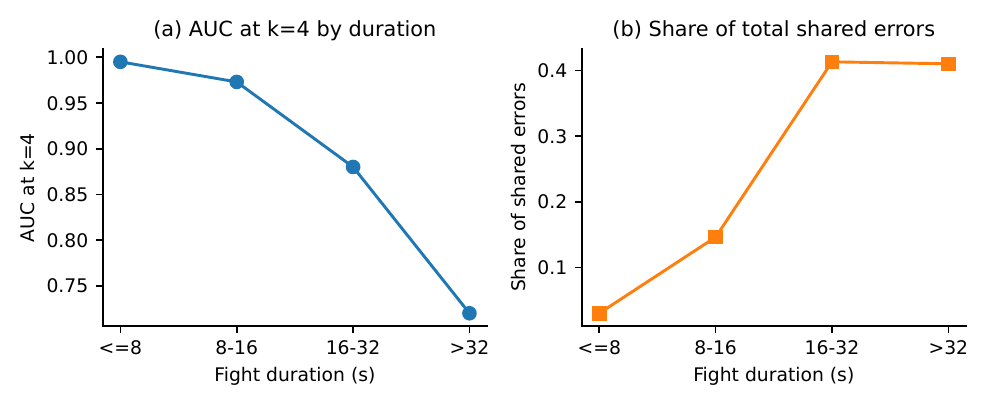}
\caption{Duration-stratified prediction difficulty at $k=4$. (a) AUC by
realized fight duration. (b) Each duration bin's share of the total shared
errors (fights on which both the student and its teacher are misclassified);
the within-bin shared-error rates are 2.6\%, 7.3\%, 17.7\%, and 29.3\%. Long
fights are a minority of the
cohort but dominate the error, which is the empirical motivation for
state-dependent observation.}
\label{fig:horizon}
\end{figure}

At a fixed checkpoint $k=4$, prediction quality falls sharply with the realized
fight duration (Table~\ref{tab:horizon}; Figure~\ref{fig:horizon}). Realized
duration is a post-outcome
variable: it is used here only for retrospective stratification and is never
provided as an input to the prediction or continuation models. The
question is therefore not whether the model can see the future, but how
difficult the same $k=4$ prediction problem turns out to be for fights that
eventually last longer.

\begin{table}[htbp]
\centering
\small
\caption{Duration-stratified prediction difficulty at a fixed $k=4$
checkpoint. Shared error is the fraction of fights in each bin on which
both the distilled student and its R2e teacher are misclassified at the 0.5
threshold. Bins are defined by realized fight duration.}
\label{tab:horizon}
\begin{tabular}{@{}lrrrr@{}}
\toprule
Duration & $n$ & AUC & Brier & Shared error \\
\midrule
$\le 8$~s & 585 & 0.995 & 0.028 & 2.6\% \\
8--16~s & 1,011 & 0.973 & 0.063 & 7.3\% \\
16--32~s & 1,179 & 0.880 & 0.140 & 17.7\% \\
$>32$~s & 707 & 0.720 & 0.224 & 29.3\% \\
\bottomrule
\end{tabular}
\end{table}

Fights longer than 16~s are 54\% of the cohort but contribute about 82\% of the
shared errors. The pattern is not a model-capacity artifact: the same student
and the same features are used; only the realized duration differs. The
practical implication is that a single early checkpoint is not equally
informative across fights, which is what motivates a state-dependent decision
about whether to wait.

Waiting helps, but only for fights that survive. On the common $d>12$ cohort,
moving from $k=4$ to $k=12$ improves HGB AUC by $+0.0471$ on Storm Point and
$+0.0513$ on E-District, with Brier reductions of 0.0271 and 0.0279
(Table~\ref{tab:hgbhorizon}). The PCD student shows the same direction, which
is what makes the wait--accuracy trade-off of Stage~III possible.

\begin{table}[htbp]
\centering
\scriptsize
\setlength{\tabcolsep}{2pt}
\caption{Effect of waiting on the common $d>12$ cohort (HGB, equal weight over
builds; Storm Point $n=930$, E-District $n=1{,}430$). Intervals are 95\%
game-level paired bootstrap intervals for $k=12$ minus $k=4$. Negative
$\Delta$Brier favours $k=12$. The point estimate and interval are bootstrap
summaries over games and need not equal the difference of the two pooled AUCs
shown.}
\label{tab:hgbhorizon}
\begin{tabular}{@{}lrrr@{}}
\toprule
Map & AUC $k=4\to k=12$ & $\Delta$AUC [95\% CI] & $\Delta$Brier [95\% CI] \\
\midrule
Storm Point & 0.8432$\to$0.8934 & $+0.0471$ $[+0.0318,+0.0636]$ & $-0.0271$ $[-0.0359,-0.0184]$ \\
E-District & 0.8396$\to$0.8916 & $+0.0513$ $[+0.0407,+0.0616]$ & $-0.0279$ $[-0.0346,-0.0211]$ \\
\bottomrule
\end{tabular}
\end{table}

\subsection{Does value-aware gating improve the frontier?}
\label{sec:res-voi}

The main comparison is the value-aware policy against fixed checkpoints. It
waits only when the current prediction is still uncertain and the fight is
likely to survive, and it falls back to the latest available checkpoint when the
fight ends early. Fixed $k=4$ is the zero reference; fixed $k=8$ reaches
$J=0.0065$ on Storm Point and $0.0073$ on E-District at $\lambda=0.0025$, and
$-0.0028$ and $-0.0021$ at $\lambda=0.005$. Table~\ref{tab:voi} reports the
cost-adjusted comparison at the two reference penalties; Table~\ref{tab:voiops}
gives the operating points. At $\lambda=0.0025$ the value-aware policy reaches
$J=0.0160$ and $0.0196$, against $0.0113$ and $0.0150$ for fixed $k=12$. At
$\lambda=0.005$ it reaches $0.0084$ and $0.0099$, against $-0.0060$ and
$-0.0020$ for fixed $k=12$. The paired contrast against fixed $k=12$ excludes
zero in all four cells.

\begin{table}[htbp]
\centering
\scriptsize
\setlength{\tabcolsep}{1.5pt}
\caption{Cost-adjusted comparison at the two reference penalties (SP = Storm
Point, ED = E-District). Each policy cell is $J(\lambda)$; the value-aware cell
also gives its 95\% game-level paired bootstrap interval. The last column is
the paired contrast of the value-aware policy against fixed $k=12$.
Survival-only and confidence-only isolate the two components of the gate.
$\Delta J$ is computed from unrounded values and may differ from the difference
of the rounded cells by 0.0001.}
\label{tab:voi}
\begin{tabular}{@{}llrrrrr@{}}
\toprule
Map & $\lambda$ & Fixed $k{=}12$ & Survival & Confidence & Value-aware $J$ [95\% CI] & $\Delta J$ vs $k{=}12$ [95\% CI] \\
\midrule
SP & 0.0025 & 0.0113 & 0.0121 & 0.0167 & 0.0160 $[0.0105,0.0209]$ & $+0.0047$ $[+0.0014,+0.0073]$ \\
SP & 0.005 & $-0.0060$ & 0.0025 & 0.0088 & 0.0084 $[0.0034,0.0129]$ & $+0.0144$ $[+0.0103,+0.0177]$ \\
ED & 0.0025 & 0.0150 & 0.0151 & 0.0198 & 0.0196 $[0.0142,0.0247]$ & $+0.0047$ $[+0.0035,+0.0058]$ \\
ED & 0.005 & $-0.0020$ & 0.0014 & 0.0099 & 0.0099 $[0.0057,0.0138]$ & $+0.0119$ $[+0.0082,+0.0154]$ \\
\bottomrule
\end{tabular}
\end{table}

Table~\ref{tab:voiops} makes the division of labour explicit. At
$\lambda=0.0025$ the value-aware policy waits 3.86~s on Storm Point and 4.70~s
on E-District, against 6.90~s and 6.79~s for fixed $k=12$, while keeping
AUC within 0.007. On E-District the action share drops from 100\% to 63.9\%,
which removes the degenerate ``always wait'' behaviour of the survival-only
gate. Relative to confidence-only, value-aware changes the fallback share by
$-0.5$~pp at $\lambda=0.0025$ and $-0.4$~pp at $\lambda=0.005$ on Storm Point,
with the action share nearly unchanged and the mean wait within 0.04~s. On E-District, where
fights are longer, the selected survival threshold is inactive: the survival
constraint binds less and the value term dominates, which is the appropriate
adaptation of the same policy to a different duration distribution. The survival
scores therefore serve a routing role: they reduce the share of waits that end
before the target and route between $k=8$ and $k=12$. The value margin decides
whether to wait at all.

\begin{table}[htbp]
\centering
\scriptsize
\setlength{\tabcolsep}{2.5pt}
\caption{Operating points and routing (SP = Storm Point, ED = E-District).
Action is the share that decided to wait; reached target and fallback are its
two exhaustive components. Shares are rounded to one decimal place; the identity
is computed from unrounded shares. Mean wait is in seconds. The three policy
rows at each map and penalty separate the value term from the continuation
term.}
\label{tab:voiops}
\begin{tabular}{@{}llrrrrrr@{}}
\toprule
Map & $\lambda$ & Policy & AUC & Brier & Mean wait & Action & Reach/fall \\
\midrule
SP & 0.0025 & Survival-only & 0.9538 & 0.0860 & 5.67 & 89.7\% & 71.8 / 17.9 \\
SP & 0.0025 & Confidence-only & 0.9512 & 0.0858 & 3.90 & 51.5\% & 44.2 / 7.3 \\
SP & 0.0025 & Value-aware & 0.9504 & 0.0866 & 3.86 & 51.4\% & 44.6 / 6.8 \\
SP & 0.005 & Survival-only & 0.9403 & 0.0977 & 2.42 & 46.8\% & 44.8 / 2.0 \\
SP & 0.005 & Confidence-only & 0.9487 & 0.0877 & 3.17 & 41.4\% & 36.7 / 4.8 \\
SP & 0.005 & Value-aware & 0.9483 & 0.0881 & 3.15 & 41.4\% & 37.1 / 4.4 \\
ED & 0.0025 & Survival-only & 0.9498 & 0.0863 & 6.63 & 100.0\% & 67.8 / 32.2 \\
ED & 0.0025 & Confidence-only & 0.9492 & 0.0864 & 4.70 & 63.9\% & 50.8 / 13.2 \\
ED & 0.0025 & Value-aware & 0.9491 & 0.0865 & 4.70 & 63.9\% & 50.8 / 13.2 \\
ED & 0.005 & Survival-only & 0.9275 & 0.1069 & 1.94 & 38.6\% & 36.4 / 2.2 \\
ED & 0.005 & Confidence-only & 0.9368 & 0.0963 & 2.35 & 31.3\% & 26.4 / 4.9 \\
ED & 0.005 & Value-aware & 0.9369 & 0.0963 & 2.35 & 31.3\% & 26.4 / 4.9 \\
\bottomrule
\end{tabular}
\end{table}

The confidence-only ablation is within 0.0008 of the value-aware policy on
Storm Point and within 0.0002 on E-District, identifying the value term as the
first-order signal. The two-step variant reduces mean wait by 0.02--0.13~s and
changes $J$ by at most 0.0004; the one-shot policy therefore captures most of the
value of a sequential controller without maintaining a multi-step state machine
online. Section~\ref{sec:res-policy} details the continuation guardrail.

\begin{figure}[htbp]
\centering
\includegraphics[width=\linewidth]{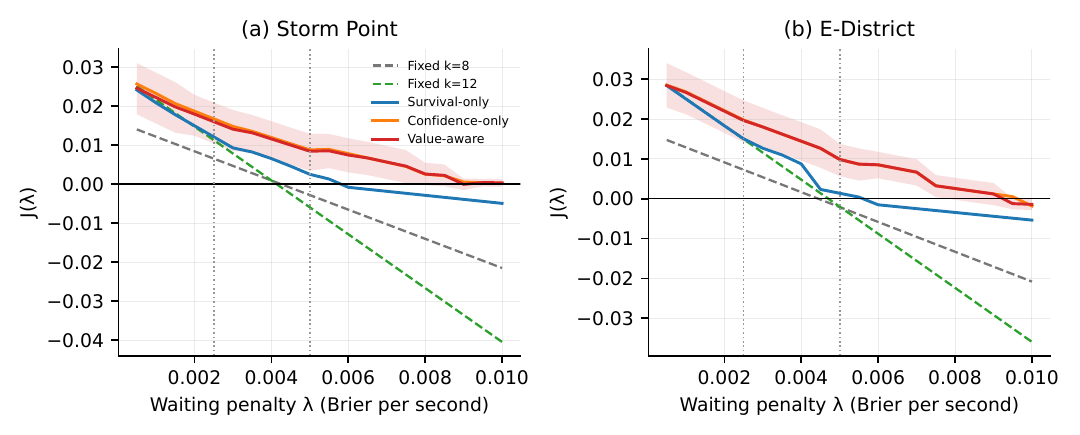}
\caption{Cost-adjusted score $J(\lambda)$ for fixed and adaptive policies.
(a) Storm Point, (b) E-District. Dashed lines are fixed checkpoints; solid
lines are survival-only, confidence-only, and value-aware policies selected on
source OOF at each $\lambda$. The shaded band is the 95\% game-level bootstrap
interval for the value-aware $J$. Vertical dotted lines mark $\lambda=0.0025$
and $0.005$.}
\label{fig:lamsweep}
\end{figure}

Figure~\ref{fig:lamsweep} sweeps $\lambda$ from 0.0005 to 0.01. The value-aware
policy is above fixed $k=12$ at 19 of 20 grid points on both maps, and the
paired interval excludes zero at 17 of 20 on Storm Point and 19 of 20 on
E-District; against fixed $k=8$ the interval excludes zero at every point on
both maps. The advantage is not an artefact of the two reference penalties.

The decision accounting is exact for the value-aware policy:
\begin{equation}
\mathrm{action\_share}=\mathrm{reached\_target}+\mathrm{fallback\_share}.
\label{eq:identity}
\end{equation}
At $\lambda=0.0025$, Storm Point gives $51.4\%\approx44.6\%+6.8\%$ and
E-District gives $63.9\%\approx50.8\%+13.2\%$; at $\lambda=0.005$,
$41.4\%\approx37.1\%+4.4\%$ and $31.3\%\approx26.4\%+4.9\%$
(Table~\ref{tab:voiops}); the displayed values are rounded to one decimal, and
the identity holds exactly for the unrounded shares in every cell. \emph{Reached target} is the share actually observed at the target
checkpoint; \emph{fallback share} is the share that decided to wait but ended
before it. Reporting only the action share would conflate the decision with the
observation, which is why the two components are separated.

The value-aware thresholds selected on source OOF are $\theta=0.45$,
$\theta_u=0.40$ on Storm Point and $\theta=0.30$, $\theta_u=0.45$ on E-District
at $\lambda=0.0025$; at $\lambda=0.005$ they are $\theta=0.45$,
$\theta_u=0.35$ and $\theta=0.30$, $\theta_u=0.30$. Target labels play no role
in their selection, and the target cohort is used for retrospective evaluation.

\subsection{Why a parsimonious gate suffices}
\label{sec:res-policy}

The gate is deliberately parsimonious: a first-order value signal decides
whether waiting is worthwhile, and a continuation model acts as a guardrail and
router. The three variants at the two reference penalties are reported in
Table~\ref{tab:ablation} of the Appendix; their $J$ cells duplicate the
survival-only, confidence-only, and value-aware columns of
Table~\ref{tab:voi}.

The continuation-only design produces differentiated operating points but a
lower cost-adjusted score; the confidence-only design is not worse than the full
policy in $J$ and is within 0.0008 on Storm Point and 0.0002 on E-District
(Table~\ref{tab:voi}). A paired game-level bootstrap of the difference
(value-aware minus confidence-only) gives $\Delta J=-0.0007$
$[-0.0019,+0.0001]$ on Storm Point at $\lambda=0.0025$, $-0.0003$
$[-0.0010,+0.0001]$ at $\lambda=0.005$, and $-0.0001$ $[-0.0004,+0.0000]$ and
$+0.00002$ $[0.00000,+0.00005]$ on E-District; the confidence margin alone
therefore already attains the frontier. This is the intended hierarchy, which we
summarise as a \emph{confidence-gated policy with a continuation guardrail}: the
value signal carries the decision, while the survival scores act as a guardrail
that avoids waits which cannot be observed and as a router between $k=8$ and
$k=12$. The guardrail's measurable effect on the decision accounting is visible
on Storm Point: it reduces the fallback share from 7.32\% to 6.79\% at
$\lambda=0.0025$ (paired difference $-0.53$~pp, 95\% CI $[-0.91,-0.15]$~pp) and
from 4.75\% to 4.38\% at $\lambda=0.005$ ($-0.38$~pp, $[-0.70,-0.08]$~pp;
Table~\ref{tab:voiops}); on E-District, where fights are longer, it does not
bind (fallback difference $0.00$~pp) and lets the value signal operate. A
two-step variant reduces wait by only 0.02--0.13~s and changes $J$ by at most
0.0004, so the one-shot policy captures most of the value of a sequential
controller without maintaining a multi-step state machine online.

\subsection{Does the policy confirm on the sealed holdout?}
\label{sec:res-holdout}

The sealed 366-game holdout is a true external read: the students and the gate
are trained on the development source, the value-aware thresholds are frozen
from source OOF, and the holdout labels enter this comparison once.
Table~\ref{tab:holdout-policy} reports the Stage III comparison on the 134 Storm
Point and 110 E-District holdout games. In all four map--penalty cells, the
value-aware policy has a higher cost-adjusted score than fixed $k=12$, and every
paired interval excludes zero. The AUC is 0.002--0.015 lower, which is the
intended trade: the policy spends less time waiting and accepts a small ranking
loss in exchange for a better cost-adjusted outcome. The holdout therefore
confirms the Stage III frontier rather than only the development-cohort
ordering.

\begin{table}[htbp]
\centering
\small
\caption{Stage III on the sealed 366-game holdout (SP: 3,707 fights / 134 games;
ED: 3,106 fights / 110 games). The cohort is the $d>4$ analysis population
with complete $k=4$ features, the same population as the first two reads; 72
Storm Point and 51 E-District fights fail these conditions. Students and gate
are
trained on the development
source; the value-aware thresholds are frozen from source OOF. $\Delta J$ is the
paired game-level contrast against fixed $k=12$. All columns are from the same
run.}
\label{tab:holdout-policy}
\begin{tabular}{@{}lrrrr@{}}
\toprule
Map & $\lambda$ & Value-aware $J$ & Fixed $k{=}12$ $J$ & $\Delta J$ [95\% CI] \\
\midrule
SP & 0.0025 & 0.0152 & 0.0090 & $+0.0062$ $[+0.0045,+0.0077]$ \\
SP & 0.005 & 0.0075 & $-0.0085$ & $+0.0160$ $[+0.0140,+0.0179]$ \\
ED & 0.0025 & 0.0191 & 0.0163 & $+0.0027$ $[+0.0012,+0.0038]$ \\
ED & 0.005 & 0.0089 & $-0.0007$ & $+0.0097$ $[+0.0062,+0.0130]$ \\
\bottomrule
\end{tabular}
\end{table}

\subsection{How does the system perform on the two resources?}
\label{sec:res-resources}

Amortized model inference cost is \textbf{2.3--7.8 microseconds per fight},
against seconds per call for the teacher: 3~ms / 1,325 rows for TabM and
2.9~ms / 1,325 rows for HGB, forward plus sigmoid/mean. This measures the model-side forward pass rather than feature
construction or end-to-end deployment latency; observation wait is
\textbf{0--6.9 seconds} (Table~\ref{tab:resource}). A single-fight batch-1
forward pass of the same TabM student takes about \textbf{0.11 ms} wall-clock on
the same GPU (model call plus dispatch, feature assembly excluded). Even at this
per-call latency, the predictor remains more than three orders of magnitude
below the observation wait.

\begin{table}[htbp]
\centering
\small
\caption{Resource table. Mean wait is in seconds; online cost is the
batch-amortized forward-pass estimate in microseconds per fight. AUC is
reported separately for Storm Point and E-District. Cells with a single value
apply to both maps.}
\label{tab:resource}
\begin{tabular}{@{}lccc@{}}
\toprule
Policy & Mean wait & Online cost ($\mu$s/fight) & AUC (SP / ED) \\
\midrule
Fixed $k=4$ & 0.00 & 2.26 & 0.9227 / 0.9145 \\
Fixed $k=8$ & 3.74 & 4.16 / 4.14 & 0.9430 / 0.9371 \\
Fixed $k=12$ & 6.90 / 6.79 & 5.75 / 5.64 & 0.9564 / 0.9501 \\
Survival-only primary & 5.67 / 6.63 & 7.40 / 7.76 & 0.9538 / 0.9498 \\
Survival-only secondary & 2.42 / 1.94 & 5.79 / 5.52 & 0.9403 / 0.9275 \\
Value-aware (0.0025) & 3.86 / 4.70 & 6.53 / 6.93 & 0.9504 / 0.9491 \\
Value-aware (0.005) & 3.15 / 2.35 & 6.15 / 5.71 & 0.9483 / 0.9369 \\
\bottomrule
\end{tabular}
\end{table}

\begin{figure}[htbp]
\centering
\includegraphics[width=\linewidth]{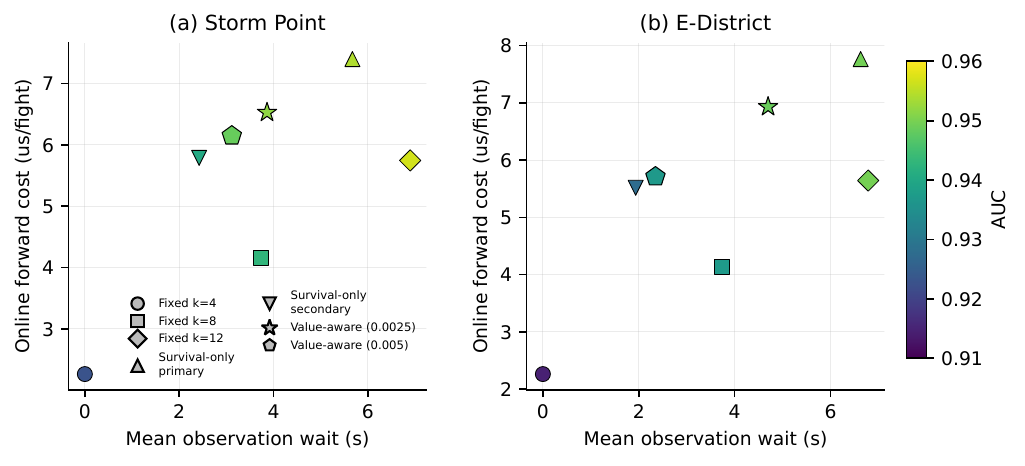}
\caption{Two-dimensional resource plane. Observation wait (s) on the $x$-axis,
online forward-pass cost ($\mu$s/fight) on the $y$-axis, and AUC as colour,
separately for (a) Storm Point and (b) E-District. Value-aware operating points
at $\lambda=0.0025$ and $0.005$ are included. The two resources are not
collapsed into one currency.}
\label{fig:resource}
\end{figure}

The inference cost is five to six orders of magnitude smaller than the wait.
Distillation has removed the compute bottleneck; the remaining operational
constraint is information-acquisition latency. This is the resource hierarchy
that motivates RAAP. Figure~\ref{fig:resource} places the operating points on
the two-dimensional resource plane.

\subsection{Summary of the results}
\label{sec:res-summary}

The event-aware representation is the first representation with a confirmed
gain (Section~\ref{sec:res-representation}). On that representation, the system
has a low-cost predictor (Section~\ref{sec:res-ni}), a strong duration-dependent
predictability signal (Section~\ref{sec:res-horizon}), and a value-aware policy
that produces a significantly better cost-adjusted frontier
(Sections~\ref{sec:res-voi}--\ref{sec:res-holdout}). Fixed long observation
remains the accuracy reference; the adaptive policy's value is in choosing when
the extra observation is worth its wait. The resource analysis
(Section~\ref{sec:res-resources}) shows that inference is negligible and
observation delay is the binding constraint.

% =====================================================================
\section{Discussion and Limitations}
\label{sec:discussion}

\subsection{Three stages of evidence}
\label{sec:layers}

RAAP is supported at three levels, and they are not additive. At the
representation level, the event block is the first representation in our
comparison with a confirmed gain; static presence and proximity are
directionally consistent but not statistically established. At the transfer
level, the 32D student preserves the teacher's $k=4$ prediction within the
prespecified margins on the sealed 366-game holdout. At the policy level, the value-aware
gate produces a cost-adjusted frontier that exceeds fixed $k=12$ over most of
the $\lambda$ range, and the sealed 366-game holdout confirms this frontier,
while fixed $k=12$ remains the raw-accuracy reference. The
representation raises the prediction level, transfer lowers its cost, and the
gate extracts the gain from waiting.

\subsection{Why the transfer works}
\label{sec:mechanism}

The teacher is not a larger version of the student. It is a frozen tabular
foundation model with an additive, low-dimensional event correction on the
log-odds scale. That structure determines what can be transferred.

The correction is a residual on the log-odds scale. The dense bilateral state
produces a base logit, the sparse event block produces an offset, and the
teacher's soft label is the sigmoid of their sum. It is a structured residual,
not an arbitrary function of the 32 inputs. A student that sees the same event
block can represent the residual directly. A student that sees only the
17-dimensional base cannot, because the information is absent from its input.
The 17D result is the counterfactual: same loss, same teacher, same folds, but
$\Delta$AUC $-0.0119$ on Storm Point and $-0.0124$ on E-District, with intervals
excluding zero (Table~\ref{tab:17d}). Adding capacity to the 17D student cannot restore
event-level information that is absent from its input; the limitation is
representational, not optimization.

The 32D student is trained on the same soft labels with a 0.5/0.5 hard/soft
mixture. The soft term carries the teacher's residual; the hard term anchors the
student to the observed outcome and keeps the teacher's calibration errors from
dominating, so the residual transfers without the teacher defining the target
outright. The result is non-inferiority at $k=4$: the $+0.0003$ AUC point
estimate has an interval that includes zero (Table~\ref{tab:ni}), and the
three-seed development check keeps the gap inside the margins
(Table~\ref{tab:seed}); the structured correction survives compression.

This also explains why the teacher is frozen. Joint fine-tuning would let the
residual structure move while the student is fitted, so the 32D input would no
longer be tied to a fixed event correction. Freezing the teacher fixes the
target of the transfer; the student's job is to realize it in a cheaper
hypothesis class. The 17D ablation shows what happens when the hypothesis class
cannot express the target.

\subsection{What the adaptive policy does and does not establish}
\label{sec:whatpolicy}

The value-aware policy does \emph{not} dominate fixed long observation on raw
accuracy. Fixed $k=12$ remains the accuracy reference: it waits for the latest
checkpoint the fight reaches and achieves the highest AUC and the lowest Brier, but it never
adapts its horizon to the observed state.

What the policy establishes is a \emph{cost-adjusted frontier}: at
$\lambda=0.0025$ it exceeds fixed $k=12$'s $J$ on both maps with 2--3~s less
wait, and at $\lambda=0.005$ both value-aware and survival-only remain positive
while fixed $k=8$ and $k=12$ are negative. The decomposition is the useful
result. The value term---is the current prediction still uncertain?---is
first-order. The continuation term---will the fight survive?---supplies
feasibility and routing; survival tells the system whether the information will
arrive, not whether it is worth waiting for. That is why the policy is framed as
value-aware rather than survival-aware.

\subsection{The resource hierarchy}
\label{sec:hierarchy}

The Stage~II distillation result changes the resource picture. Before
distillation, the teacher's per-call cost is measured in seconds. After
distillation, the student's batch-amortized forward pass is measured in
microseconds per fight. The online compute bottleneck is largely removed.

What remains is observation delay. A fight may end before the next checkpoint;
the system can decide to wait but cannot control whether the information will
arrive. This is why action share and reached target must be reported
separately: deciding to wait and actually observing the next checkpoint are
different events.

The resource hierarchy is the core RAAP argument:
\begin{quote}
Capability distillation reduces the computational burden, making information
acquisition latency the dominant operational constraint.
\end{quote}
The layered design is also an engineering advantage. The base predictor is
swappable (HGB, TabICLv2, TabM) without retraining the base; R2e is a
lightweight post-hoc correction fitted on the base's out-of-fold probabilities.
The frozen teacher fixes the distillation target, and the policy thresholds can
be updated for a new $\lambda$ without retraining the predictor. These are properties a jointly
optimized end-to-end model would not provide.

\subsection{Scope of the evidence}
\label{sec:scope}

The empirical scope is the ALGS replay data used in this study: Storm Point and
E-District, with the development target builds and the frozen feature and
teacher protocols. The sealed 366-game holdout confirms the R2e prediction
gain, the $k=4$ non-inferiority result, and the Stage~III cost-adjusted
frontier; policy thresholds remain source-only.

The policy thresholds are selected on source out-of-fold predictions and frozen
before the target read; target labels are not used for threshold selection. The
target cohort is therefore a source-calibrated policy evaluation. Game-level
bootstrap quantifies sampling uncertainty; a prospective fresh-tournament test
is left to future work.

We describe the policy results as a \textbf{source-calibrated target-cohort
evaluation} on the development cohort, confirmed on the sealed holdout in
Section~\ref{sec:res-holdout}.

\subsection{Limitations}
\label{sec:limitations}

\begin{itemize}
\item \textbf{Data scope and external validity.} The ``bilateral'' baseline
already contains static third-party presence counts, so the comparison isolates
directional event content over presence and proximity rather than a full
three-team identity model. The event-level gain varies across builds (the
weakest is $+0.006$ and not significant), and overlapping fights can count the
same event more than once (21.4\% of event-fight pairs, maximum 7). The policy
evidence covers Storm Point and E-District; a fresh-tournament or cross-season
test is future work.
\item \textbf{Seeds and holdout.} The teacher labels at all checkpoints are
nested, and target evaluation uses real labels. All three holdout reads (R2e
prediction, capability transfer, and Stage III) are single-seed; a three-seed
development check (Table~\ref{tab:seed}) keeps the student within the same
margins.
\item \textbf{Gate and cost proxies.} The value term is the confidence margin
$\lvert p_4-0.5\rvert$, a transparent first-order proxy; the continuation model
supplies feasibility and routing. The online cost is a batch-amortized
model-side estimate, not an end-to-end deployment latency, and $\lambda$ is a
Brier-equivalent penalty per second. The frontier is a sensitivity surface over
$\lambda$.
\item \textbf{One-shot policy and fallback.} The main policy decides at $k=4$
and does not re-decide at $k=8$; the two-step ablation reduces mean wait by at
most 0.13~s. When a fight ends before the target checkpoint, the system falls
back to the latest available checkpoint prediction rather than a terminal-state
prediction.
\end{itemize}

\subsection{Future work}
\label{sec:change}

The current conclusions would be strengthened or revised by:
\begin{enumerate}
\item a fresh-tournament sample with the frozen policy, at a prespecified
feasible allocation (about 210 games, e.g., 110 Storm Point / 100 E-District,
for a 50\% effect at 80\% joint power);
\item a calibrated value-of-information regressor, to replace the confidence
margin with an explicit expected-gain estimate;
\item multiple seeds and a third map, to separate model variance from map
effects;
\item a measured waiting cost from a downstream action model, to replace the
Brier-equivalent penalty with a calibrated utility.
\end{enumerate}
These extensions would raise the evidence level beyond the present study.

\subsection{Broader applicability}
\label{sec:broader}

The same structure---a dense baseline prior, sparse directional shocks, and a
decision window that can close---appears in real-time fraud detection, clinical
deterioration triage, and cyber-intrusion response. RAAP's ingredients are not
tied to battle royale: a frozen prior with an event-conditioned correction, a
distilled student that makes the correction cheap, and a value-aware observation
policy. The present evidence is from ALGS; extending the pipeline to a second
domain is future work.

\subsection{Conclusion}
\label{sec:conclusion}

RAAP demonstrates a layered approach to prediction in event-structured dynamic
interactions. It represents directional external interventions, transfers the
resulting predictive capability to lightweight multi-horizon predictors, and
allocates observation effort according to both the predicted availability of the
next checkpoint and the value of the information it would provide. In ALGS
replay evaluation, event-conditioned enhancement yields consistent gains across
three backbones, the distilled $k=4$ student is non-inferior to its corrected
teacher within prespecified tolerances, and value-aware checkpoint selection
significantly improves the cost-adjusted score over fixed checkpoints across
most of the waiting-cost range, and the sealed 366-game holdout confirms this
frontier, while fixed $k=12$ remains the raw-accuracy reference. The resource analysis further shows that, after capability transfer,
measured online forward-pass cost is small relative to the time required to
acquire later observations. These results establish adaptive information
acquisition as an important component of resource-aware predictive-system
design.

% =====================================================================

\appendix
\setcounter{table}{0}
\renewcommand{\thetable}{A.\arabic{table}}
\section{Supplementary tables}
\label{sec:appendix}

This appendix collects secondary tables removed from the main text: the per-build real-versus-sham detail (Table~\ref{tab:sham}), the holdout EVW read (Table~\ref{tab:external-evw}), seed stability (Table~\ref{tab:seed}), and the gate ablation (Table~\ref{tab:ablation}).

\begin{table}[htbp]
\centering
\small
\caption{Real event versus misattributed-event sham at $k=4$: AUC difference.
The sham permutes the event-to-team assignment while keeping counts and timing;
the reported quantity is real minus sham. Equal weight over the seven builds.}
\label{tab:sham}
\begin{tabular}{@{}llrr@{}}
\toprule
Map & Build & Real $-$ sham & 95\% CI \\
\midrule
SP & J66 & $+0.0260$ & $[+0.0135,+0.0433]$ \\
SP & J48 & $+0.0096$ & $[+0.0002,+0.0221]$ \\
SP & J49 & $+0.0033$ & $[-0.0038,+0.0105]$ \\
ED & J48 & $+0.0099$ & $[+0.0012,+0.0200]$ \\
ED & J35 & $+0.0097$ & $[+0.0008,+0.0184]$ \\
ED & J66 & $+0.0258$ & $[-0.0005,+0.0486]$ \\
ED & J77 & $+0.0151$ & $[+0.0069,+0.0265]$ \\
\midrule
Equal-weight & -- & $+0.0142$ & $[+0.0092,+0.0192]$ \\
\bottomrule
\end{tabular}
\end{table}

\begin{table}[htbp]
\centering
\footnotesize
\setlength{\tabcolsep}{3pt}
\caption{First read: frozen expected-value-of-waiting (EVW) policy on the
sealed holdout. Entries are Brier loss at the mean observation time, written as
loss@time with time in seconds; E0 is the base predictor, E1 adds R2e, and
$\Delta$loss is E1$-$E0. WE is World's Edge.}
\label{tab:external-evw}
\begin{tabular}{@{}llrrr@{}}
\toprule
Map & Budget & E0 loss@time & E1 loss@time & $\Delta$loss [95\% CI] \\
\midrule
SP & 2~s & 0.1251@1.87 & 0.1200@1.89 & $-0.0050$ $[-0.0079,-0.0021]$ \\
SP & 4~s & 0.1200@3.88 & 0.1149@3.87 & $-0.0051$ $[-0.0076,-0.0028]$ \\
ED & 2~s & 0.1339@1.68 & 0.1308@1.71 & $-0.0032$ $[-0.0065,+0.0002]$ \\
ED & 4~s & 0.1244@3.47 & 0.1196@3.42 & $-0.0049$ $[-0.0081,-0.0017]$ \\
WE & 2~s & 0.1220@1.93 & 0.1136@2.01 & $-0.0084$ $[-0.0125,-0.0046]$ \\
WE & 4~s & 0.1148@3.37 & 0.1068@3.44 & $-0.0080$ $[-0.0116,-0.0049]$ \\
\bottomrule
\end{tabular}
\end{table}

\begin{table}[htbp]
\centering
\small
\caption{Seed stability of the $k=4$ student on the development cohort (three
seeds; the sealed holdout is not re-read). Entries are student minus teacher on
the same target rows. All cells are inside the margins of Eq.~\eqref{eq:ni}.}
\label{tab:seed}
\begin{tabular}{@{}llrr@{}}
\toprule
Map & Seed & $\Delta$AUC & $\Delta$Brier \\
\midrule
Storm Point & 0 & $-0.0012$ & $+0.0008$ \\
Storm Point & 1 & $-0.0017$ & $+0.0004$ \\
Storm Point & 2 & $-0.0010$ & $+0.0004$ \\
E-District & 0 & $+0.0009$ & $-0.0010$ \\
E-District & 1 & $+0.0008$ & $-0.0005$ \\
E-District & 2 & $+0.0013$ & $-0.0014$ \\
\bottomrule
\end{tabular}
\end{table}

\begin{table}[htbp]
\centering
\small
\caption{Gate ablation at the two reference penalties. Each cell is
$J(\lambda)$; the value-aware policy is the main system.}
\label{tab:ablation}
\begin{tabular}{@{}lrrrr@{}}
\toprule
Variant & SP $J(0.0025)$ & SP $J(0.005)$ & ED $J(0.0025)$ & ED $J(0.005)$ \\
\midrule
Continuation-only & 0.0121 & 0.0025 & 0.0151 & 0.0014 \\
Confidence-only & 0.0167 & 0.0088 & 0.0198 & 0.0099 \\
Value-aware & 0.0160 & 0.0084 & 0.0196 & 0.0099 \\
\bottomrule
\end{tabular}
\end{table}

\section*{CRediT authorship contribution statement}
\textbf{Minxing Wang:} Conceptualization, Methodology, Software, Investigation, Writing -- original draft, Writing -- review \& editing. \textbf{Pavel Braslavski:} Methodology, Supervision, Writing -- review \& editing. \textbf{Dmitry I. Ignatov:} Supervision, Validation, Writing -- review \& editing.

\section*{Declaration of Competing Interest}
The authors declare that they have no known competing financial interests or personal relationships that could have appeared to influence the work reported in this paper.

\bibliography{references}

\end{document}